%% file: main.tex
\ifdefined\pdfsuppressptexinfo
\fi

\documentclass[acmsmall,nonacm]{acmart}

\usepackage{algorithmic}
\usepackage{graphicx}
\usepackage{subcaption}
\usepackage{textcomp}
\usepackage{xcolor}
\usepackage{enumitem}
\usepackage{pifont}

\newcommand{\circled}[1]{\ding{\the\numexpr171+#1\relax}}

\usepackage{algorithm}
\usepackage{wrapfig}
\usepackage{tikz}

\newcommand{\pagecheck}[3]{%
  \typeout{== Page check: #1 = #2 page(s), limit #3 ==}%
  \ifnum#2>#3\relax
    \PackageWarningNoLine{page-check}{%
      PAGE LIMIT EXCEEDED: #1 uses #2 pages, the limit is #3}%
  \fi}

\begin{document}

\title{Toward Reliable RAN and Unthrottled LLM Serving for AI-and-RAN}

\author{Hwiju Cho}
\affiliation{%
  \institution{Korea University}
  \city{Seoul}
  \country{Republic of Korea}}

\author{Younghun Go}
\affiliation{%
  \institution{Korea University}
  \city{Seoul}
  \country{Republic of Korea}}

\author{Joonhyuk Kang}
\affiliation{%
  \institution{Korea University}
  \city{Seoul}
  \country{Republic of Korea}}

\author{Chuck Yoo}
\authornote{Corresponding authors.}
\affiliation{%
  \institution{Korea University}
  \city{Seoul}
  \country{Republic of Korea}}

\author{Gyeongsik Yang}
\authornotemark[1]
\affiliation{%
  \institution{Korea University}
  \city{Seoul}
  \country{Republic of Korea}}
\authorsaddresses{}
\begin{abstract}
AI-and-RAN shares a GPU between radio access network (RAN) physical-layer (PHY) processing and large language model (LLM) serving in the mobile networks. To be practical, it must provide both 1) PHY reliability, meeting the 1~ms slot deadline in 99.999\% of all slots, and 2) high LLM throughput. State-of-the-art (SOTA) frameworks pursue both goals by adjusting the streaming multiprocessor (SM) quotas for the PHY and LLM as PHY load varies. However, we show that they achieve neither: the PHY misses its deadline in 5.4--37.9\% of slots, and the LLM reaches only 0--68\%  of its ideal throughput. We identify two root causes. First, quota switching overrun: quota switching takes milliseconds to seconds, which spans up to thousands of slots. Second, protective throttling: the frameworks cannot size the proper quotas for co-execution of PHY and LLM, so they leave either spare GPU capacity idle or pause the LLM to guarantee the PHY. We propose Glare, a new AI-and-RAN framework that solves both. Glare decouples GPU memory from pre-created SM contexts and reshapes LLM execution into sub-slot units so that every quota switching finishes before the next slot begins without any reload. Glare also builds on our finding that the right SM quota absorbs the slowdown that the LLM causes to the PHY and fits per-slot quotas, which removes both the idle SMs and the LLM pauses. With NVIDIA Aerial on real-world workloads, Glare achieves 99.999\% PHY reliability, reducing the deadline violations by more than three orders of magnitude, and improves LLM throughput by up to 3.85$\times$ over SOTAs.
\end{abstract}

\maketitle

\input{01_introduction}
\input{02_background}

\input{03-motivation}
\input{04_design}
\input{05_evaluation}
\input{06_relatedworks_conclusion}

\section*{AI Usage Disclosure}
We used Claude Code to assist with part of Glare implementation and to help write experiment scripts. The authors manually reviewed all of the code and checked it for errors and correctness. We did not use generative AI for the research idea, the core method, or the initial draft.

\clearpage
\pagecheck{main content}{\the\numexpr\value{page}-1\relax}{16}

\bibliographystyle{ACM-Reference-Format}
\bibliography{references}

\clearpage
\edef\appstartpage{\the\value{page}}
\appendix
\input{Appendix}
\clearpage
\pagecheck{appendices}{\the\numexpr\value{page}-\appstartpage\relax}{4}

\end{document}

%% file: 01_introduction.tex
\section{Introduction}
\label{sec:introduction}

Recent radio access networks (RANs) accelerate compute-intensive physical-layer (PHY) processing on GPUs to meet strict deadlines \cite{yinyangran, caora}, as in NVIDIA AI Aerial \cite{nvidia_aerial} and commercial deployments \cite{nvidia_mwc26_airan, softbank_aitras_rtxpro}. The computational load of the PHY (PHY demand) varies with cellular traffic: its peak can require the whole GPU, but below the peak, part of the GPU is left unused as spare capacity. To exploit this spare capacity, \textit{AI-and-RAN} shares the GPU between the PHY and user-facing AI services. So, one infrastructure supports both PHY connectivity and AI inference without dedicated GPUs, which improves utilization and amortizes deployment costs \cite{airan}. Among AI services, large language model (LLM) serving is particularly attractive, since an LLM at the RAN edge reduces response latency and keeps user data local \cite{qu2025mobile, kholmatov2025aora}, as demonstrated by SoftBank's AITRAS \cite{softbank_aitras}.

The key for practical AI-and-RAN is to satisfy two requirements together: \textit{1) PHY reliability} and \textit{2) LLM throughput}. First, PHY reliability is the precondition for sharing the GPU, as the RAN must maintain its connectivity quality regardless of the LLM. The RAN processes signals in fixed time units called slots (e.g., 1\,ms), and the PHY must finish each slot before the next one begins. Carrier-grade RANs require meeting the deadline in at least 99.999\% of slots \cite{concordia}, as even one miss degrades communication quality \cite{concordia} and repeated misses take a cell offline \cite{kalia2025towards}. Second, LLM throughput is the benefit that sharing the GPU brings. The LLM is a best-effort workload that runs on the spare capacity, so its value depends on using the spare capacity without waste.

State-of-the-art (SOTA) AI-and-RAN frameworks, such as CAORA \cite{caora}, YinYangRAN (YYR) \cite{yinyangran}, and Beaver \cite{beaver}, aim to meet both requirements through GPU partitioning. GPU partitioning 1) determines a GPU quota, i.e., a share of the streaming multiprocessors (SMs), for each of the PHY and the LLM as PHY demand changes, and 2) switches both workloads to the new quotas (\S\ref{sec:gpu-partitioning}). When PHY demand rises, the PHY gets a larger quota and the LLM a smaller one, and vice versa. In principle, this satisfies both requirements, as the PHY always has enough SMs for its demand and the LLM takes all the rest.
However, our motivating experiments reveal that SOTA frameworks provide neither PHY reliability nor high LLM throughput in practice (\S\ref{sec:motivation}). The PHY misses its deadline in 5.4--37.9\% of slots, exceeding the 0.001\% limit of 99.999\% reliability by over three orders of magnitude. Meanwhile, the LLM reaches only 0--68\% of the throughput in the ideal scenario, where it runs alone on each slot's spare capacity without switching overhead.

Our in-depth analysis reveals two root causes in their GPU partitioning. First, we identify ``quota switching overrun,'' that is, quota switching does not finish before the slot begins, so the PHY misses its deadlines and the LLM stalls in the meantime (\S\ref{sec:motivation:c1}). In CAORA and YYR, quota switching destroys and recreates GPU contexts. It takes 1.5--1.9 s to restart the PHY, which spans more than a thousand slots, and even longer for the LLM to reload its model. Beaver removes this restart, but its switching still takes 5.2 ms, because the new quotas take effect only after the GPU commands that are already submitted (e.g., LLM CUDA graphs) finish and release their SMs.

Second, we identify ``protective throttling,'' that is, the SOTA frameworks protect the PHY by holding the LLM back (\S\ref{sec:motivation:c2}). So, even if every switching finishes in time, the LLM cannot fully use the spare capacity. CAORA and YYR set one quota for the peak demand of a long window, which gives the PHY 6.2--19.5$\times$ the SMs that a slot needs and leaves the excess SMs idle. Beaver determines the quota for every slot, but accounts only for the PHY running alone. When the PHY and LLM run together, however, the LLM slows the PHY down, as they contend for other GPU resources (e.g., GPU memory). Because its quota does not reflect this slowdown, Beaver rather pauses the LLM during memory-critical PHY phases, which throttles the LLM for 18.2\% of the time.

To overcome both problems, we propose Glare, a new AI-and-RAN framework that provides both PHY reliability and high LLM throughput. The key idea of Glare is to finish every quota switching before its slot begins and to fit every quota to its slot without holding the LLM back. First, to eliminate quota switching overrun, Glare removes from a switching both the restart and the wait for the submitted commands. Instead, Glare introduces ``lane switching'' (\S\ref{sec:skeleton_pairs}), in which GPU memory stays in place while ``compute lanes'' are ready in advance for every quota, so no context is recreated and no data is reloaded. With ``LLM kernel tailoring'' (\S\ref{sec:LLM segments}), the LLM runs in ``segments'', designed to be shorter than a slot, so the LLM can always free their SMs for the PHY before the next slot begins. Second, to eliminate protective throttling, Glare introduces ``joint quota fitting'' (\S\ref{sec:profiler}), which builds on our observation that the right SM quota absorbs the slowdown that the co-running LLM causes to the PHY. So, Glare gives every slot the right quota for its demand, which removes both the idle SMs and LLM pauses. Lastly, ``slot orchestrator'' (\S\ref{sec:controller}) applies Glare's designs in every slot at run time.

We implement Glare on NVIDIA AI Aerial and evaluate it with real-world RAN workloads and diverse LLMs (\S\ref{implementation_and_evaluation}). The key contributions of this study are as follows:
\begin{itemize}[leftmargin=*,nosep]
\item Show for the first time that SOTA frameworks provide neither PHY reliability nor high LLM throughput, and identify quota switching overrun and protective throttling as root causes (\S\ref{sec:motivation}).
\item Propose Glare, which combines lane switching, LLM kernel tailoring, joint quota fitting, and slot orchestrator to finish every quota switching before its slot begins and to fit every quota to its slot without LLM pauses (\S\ref{sec:design}).
\item Achieve 99.999\% PHY reliability, which is more than three orders of magnitude fewer deadline violations, and by up to 3.85$\times$ the LLM throughput of SOTA frameworks (\S\ref{sec:eval:main}).
\end{itemize}

%% file: 02_background.tex
\section{Background}
\label{sec:background_and_motivation}
\newsavebox{\figdeploy}
\newsavebox{\figmech}

\begin{figure}[t]
  \centering
  \captionsetup{skip=2pt}
  \begin{minipage}[b]{0.17\textwidth}
    \centering
    \includegraphics[width=\linewidth]{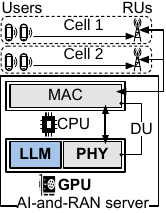}
    \caption{AI-and-RAN deployment.}
    \label{fig:deployment}
  \end{minipage}\hfil
  \begin{minipage}[b]{0.75\textwidth}
    \centering
    \addtocounter{figure}{1}
    \begin{subfigure}[b]{0.3550\linewidth}\centering\includegraphics[width=\linewidth]{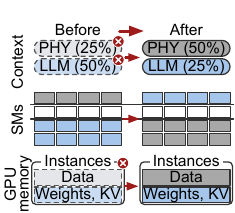}\caption{MIG}\label{fig:3a}\end{subfigure}\hfill
    \begin{subfigure}[b]{0.3095\linewidth}\centering\includegraphics[width=\linewidth]{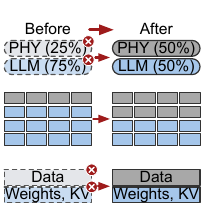}\caption{MPS}\label{fig:3b}\end{subfigure}\hfill
    \begin{subfigure}[b]{0.3095\linewidth}\centering\includegraphics[width=\linewidth]{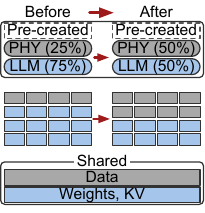}\caption{GC}\label{fig:3c}\end{subfigure}
    \addtocounter{figure}{-1}
    \caption{GPU partitioning mechanisms. X-marks: re-initialized parts for switching.}
    \label{fig:3}
  \end{minipage}
\end{figure}

\subsection{AI-and-RAN}
\label{sec:airan}
Fig.~\ref{fig:deployment} shows the AI-and-RAN architecture. Radio units (RUs) exchange radio signals with users across cells (one cell per RU), and a distributed unit (DU) processes these signals for a group of cells \cite{understanding_oran}. Within the DU, medium access control (MAC) schedules user transmissions on the CPU, while the PHY runs on the GPU (gray) alongside a pre-configured LLM (blue), sharing the GPU's SMs and memory \cite{nvidia_aerial}. Operators are moving this architecture toward commercial deployment. For example, SoftBank developed AITRAS for its commercial network, which runs the PHY and LLM-based services (e.g., LLM that controls robots) together on an NVIDIA RTX PRO 6000 \cite{softbank_aitras, 
softbank_aitras_rtxpro}. T-Mobile and Indosat also demonstrated their field tests and pre-commercial validation \cite{nvidia_mwc26_airan}.

\noindent\textbf{PHY workload.} 
Following other studies \cite{yinyangran, garcia2021nuberu, concordia, cloudric}, we focus on the 5G NR uplink, which is more compute-intensive than the downlink \cite{concordia, beaver}, with a 1~ms slot (numerology~0) \cite{3gpp_slot}. In each slot, users transmit transport blocks (TBs). Each TB has assigned physical resource blocks (PRBs) and a modulation order, and is split into code blocks (CBs) for error-correction decoding \cite{3gpp_coding}. The TBs of a slot are known before it begins: while the PHY processes a slot, the MAC schedules upcoming transmissions at least one slot ahead and announces its TBs with ``uplink grants'' \cite{garcia2021nuberu, cloudric}.

The PHY must finish a slot, from signal arrival to returning the decoded TBs of all cells to the MAC, within the 1~ms deadline (\S\ref{sec:introduction}); otherwise, the slot's data is dropped. Thus, the PHY demand of a slot is determined by the TBs, PRBs, modulation orders, and CBs that it carries across all cells.

\noindent\textbf{LLM workload.}
The LLM serves each user prompt in two phases: prefill processes the whole prompt at once, and decode then generates the response one token per step. So, LLM throughput is measured as the number of tokens generated per second. To serve prompts, the LLM keeps two kinds of data in GPU memory. One is the weights of the pre-configured LLM, gigabytes of parameters that are loaded once at startup. The other is the key--value (KV) cache, which stores the intermediate states of the prompt and the preceding tokens so that each decode step does not recompute them \cite{kwon2023pagedattention}. Both belong to the GPU context (process) of the LLM. So, if the context is terminated, the LLM has to reload the weights and recompute the KV cache of every active request.

On this data, the LLM computes with GPU functions called kernels. Serving engines launch the kernels of a decode step together as CUDA graph to amortize the launch overhead \cite{nvidia_cuda_graphs, vllm_cuda_graphs}. However, GPU cannot preempt a kernel once it is launched \cite{zhao2025tally}. So, launched kernel or CUDA graph holds its SMs until it finishes.

\subsection{GPU Partitioning}\label{sec:gpu-partitioning}

\subsubsection{Quota determination}
The PHY receives the data of a slot (PHY demand) at once and has a 1~ms deadline for it (\S\ref{sec:airan}). Such PHY demand varies widely \cite{concordia}: even within a single second of our trace (\S\ref{sec:eval:setup}), the heaviest slot carries 80$\times$ as much data as the lightest non-empty slot (Appendix~\ref{xx}). To handle varying PHY demand, SOTA frameworks determine the quota either 1) per fixed time window or 2) per slot. In the per-window case, CAORA and YYR determine one quota every five minutes and every 1~s, respectively, and use it throughout the window across many slots. In the per-slot case, Beaver determines a new quota for every slot.

For every such interval, each framework decides the PHY quota from the amount of PHY demand, and the LLM uses the remaining SMs. The PHY quota must be large enough to meet the deadline, while every SM beyond that is taken from the LLM; thus, the best PHY quota for a slot is the smallest one that meets the deadline. We call the minimum SMs with which the PHY consistently meets a slot's deadline when running alone on the GPU the ``PHY floor'' per slot. The spare capacity of the slot (\S\ref{sec:introduction}) is then all SMs in the GPU minus its PHY floor.

To decide this quota, SOTA frameworks first obtain the PHY demand for each interval and then convert it to SM quota using their respective offline models. First, CAORA and YYR predict the upcoming window's demand from past observations (i.e., active users in CAORA and TBs of the last window in YYR), whereas Beaver obtains the slot's demand from its uplink grants (\S\ref{sec:airan}). Then, each framework converts this demand into the SMs needed by the PHY via its offline model: reinforcement learning in trace-driven simulations for CAORA, neural network trained on PHY measurements for YYR, and least-squares regression fitted to PHY measurements for Beaver.

\subsubsection{GPU quota switching}\label{sec:quota-switch}
The GPU quota switching applies each determined quota to the PHY and the LLM by one of three NVIDIA GPU partitioning mechanisms: 1) multi-instance GPU (MIG) \cite{nvidia_mig} in CAORA, 2) multi-process service (MPS) \cite{nvidia_mps} in YYR, and 3) green context (GC) \cite{nvidia_cuda_green_contexts} in Beaver.
Fig.~\ref{fig:3} shows the PHY and the LLM on one GPU under each mechanism as the PHY quota grows from 25\% to 50\% of the SMs (red arrows). On the GPU, a workload runs in a CUDA context (process), so Fig. \ref{fig:3} draws the PHY and the LLM as contexts. We compare the mechanisms in what they isolate and how they change a quota.

\noindent\textbf{Isolation.}
First, MIG divides the GPU into instances of vendor-predefined sizes (e.g., two instances with 50\% of resources each) and runs each workload's CUDA context per instance with its own SMs, GPU memory, and on-chip L2 cache (Fig. \ref{fig:3a}). Second, MPS limits the SM quota of each CUDA context. Each context has its own GPU memory address space, while contexts share the L2 cache (Fig. \ref{fig:3b}). Third, GC divides SMs among lightweight green contexts created within a single CUDA context (Fig.~\ref{fig:3c}). So, with GC, the PHY and the LLM should be in a single CUDA context, sharing one GPU memory address space and the L2 cache, and cannot be implemented independently. Because neither GPU memory nor the L2 cache is isolated, the LLM can slow the PHY down under heavy concurrent memory access; thus, Beaver makes the LLM wait (stop) before memory-intensive operations while the PHY is in a memory-critical phase \cite{beaver}.

\noindent\textbf{Quota change.}
When a quota changes, MIG and MPS cannot change the SMs of a running CUDA context. The context must be destroyed and recreated---on another instance in MIG and with another limit in MPS (red icons in Figs.~\ref{fig:3a} and \ref{fig:3b})---so its GPU memory data is deleted (dashed boxes) and must be reloaded (\S\ref{sec:airan}), which takes long (e.g., 1.06 s for MIG and 564 ms for MPS \cite{beaver}). In contrast, GC allows green contexts with different SMs to coexist within the CUDA context. So, GC creates green contexts for every quota in advance, and a quota change only selects other green contexts without destroying the CUDA context or its data (Fig. \ref{fig:3c}).

%% file: 03-motivation.tex
\section{Motivating Experiments}
\label{sec:motivation}

\subsection{Setup}
\label{sec:motivation:setup}

\noindent\textbf{Workloads.}
Following prior work \cite{concordia}, we use real-world RAN uplink workload \cite{traffictrace} and take its busiest 30-minute period as a representative case (other periods show similar trends, trace details in Appendix~\ref{xx}). For the PHY, we run NVIDIA Aerial's PUSCH L1 pipeline \cite{nvidia:aerial_ngc}. For the LLM, we run Llama~2 7B \cite{llama2} serving telecommunications prompts from TeleQnA \cite{maatouk2025teleqna}.

\noindent\textbf{Testbed.}
The PHY and the LLM share an NVIDIA RTX PRO 6000 GPU (188 SMs, 96~GB memory), matching commercial AI-and-RAN practices \cite{softbank_aitras_rtxpro}, on a server with a 32-core AMD EPYC 7502 CPU, CUDA 13.3, and driver 610.43.02, with the GPU clock locked at 2340 MHz.

\noindent\textbf{Baselines.}
We evaluate the three SOTA frameworks (\S\ref{sec:gpu-partitioning}):
\begin{itemize}[leftmargin=*, topsep=0pt]
  \item \textbf{CAORA} \cite{caora}: MIG-based partitioning. As the CAORA paper evaluates it by simulation, we faithfully implement it on a real GPU as described and evaluate CAORA-5m and CAORA-1s with five-minute and 1~s quota determination intervals.%
  \item \textbf{YYR} \cite{yinyangran}: MPS-based partitioning switched every 1~s. Following the paper, we evaluate YYR-90 and YYR-99 for 90\% and 99\%, whose reliability targets are 90\% and 99\%.
  \item \textbf{Beaver} \cite{beaver}: GC-based partitioning with pre-created green contexts and LLM suspension during memory-critical PHY phases.
\end{itemize}

\noindent\textbf{Metrics.}
We measure 1) PHY reliability via deadline violation rate, the fraction of slots missing 1~ms deadline (99.999\% reliability tolerates 0.001\%), and 2) LLM throughput in tokens/s.

\newlength{\motH}
\newsavebox{\motA}\newsavebox{\motB}\newsavebox{\motC}\newsavebox{\motD}
\begin{figure}[t]
    \centering
    \setlength{\motH}{57pt}%
    \captionsetup{skip=2pt,justification=centering}
    \captionsetup[sub]{skip=1pt}
    \sbox{\motA}{%
        \subcaptionbox{PHY\label{fig:deadline_violation}}{\includegraphics[height=\motH]{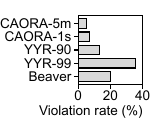}}%
        \subcaptionbox{LLM\label{fig:llm_throughput}}{\includegraphics[height=\motH]{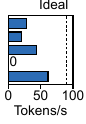}}}%
    \addtocounter{figure}{1}\setcounter{subfigure}{0}%
    \sbox{\motB}{%
        \subcaptionbox{PHY\label{fig:switch_latency_phy}}{\includegraphics[height=\motH]{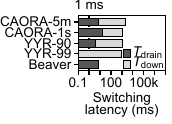}}%
        \subcaptionbox{LLM\label{fig:switch_latency_llm}}{\includegraphics[height=\motH]{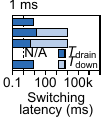}}}%
    \addtocounter{figure}{-1}%
    \sbox{\motC}{\raisebox{4.2pt}{\includegraphics[height=0.88\motH]{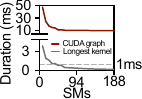}}}%
    \sbox{\motD}{\includegraphics[height=\motH]{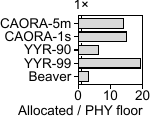}}%
    \usebox{\motA}\hfill\usebox{\motB}\hfill\usebox{\motC}\hfill\usebox{\motD}
    \par
    \begin{minipage}[t]{\wd\motA}
        \caption{PHY violations and LLM throughput.}
        \label{fig:reliability_throughput}
    \end{minipage}\hfill
    \begin{minipage}[t]{\wd\motB}
        \caption{Quota switching latency breakdown.}
        \label{fig:switch_latency}
    \end{minipage}\hfill
    \begin{minipage}[t]{\wd\motC}
        \caption{LLM kernel duration.}
        \label{fig:kernel_duration}
    \end{minipage}\hfill
    \begin{minipage}[t]{\wd\motD}
        \caption{Oversized quotas.}
        \label{fig:overallocation_value_mo}
    \end{minipage}
\end{figure}

\subsection{Problem: Poor Reliability and Throughput}\label{sec:motivation:overview}
\noindent\textbf{PHY reliability.} 
Fig.~\ref{fig:deadline_violation} shows that the PHY misses its deadline in 5.4\% of slots under CAORA-5m, 7\% under CAORA-1s, 13.5\% under YYR-90, 37.9\% under YYR-99, and 20.2\% under Beaver---exceeding the 0.001\% limit by over three orders of magnitude.
  
\noindent\textbf{LLM throughput.} 
We compare each framework against the ideal throughput (\S\ref{sec:introduction}), obtained by measuring standalone LLM throughput at each SM count and averaging over the spare capacities of all slots with zero switching overhead. 
In Fig.~\ref{fig:llm_throughput}, CAORA-5m, CAORA-1s, YYR-90, YYR-99, and Beaver generate 28.4, 21, 43.3, 0, and 61.5~tokens/s, against 89.9~tokens/s in the ideal scenario (31.6\%, 23.4\%, 48.2\%, 0\%, and 68.4\% efficiency). The LLM of YYR-99 never runs, because YYR-99 gives the PHY all SMs in most windows and aborts LLM weight reloading before completion in the rest.

\subsection{Cause 1: Quota Switching Overrun}\label{sec:motivation:c1}
A quota switching must complete before its slot begins. Figs.~\ref{fig:switch_latency_phy} and \ref{fig:switch_latency_llm} show the average switching latency of the PHY and the LLM, i.e., the time from switching start until each runs under its new quota. In every SOTA framework, the latency far exceeds the 1~ms slot.\footnote{Note two cases in the figures. As explained above, LLM's YYR-99 is N/A since it gives all SMs to the PHY. CAORA-5m switches only once in the period, so its bars are averages over one switching (\S\ref{discussion}).}

Analyzing the latency, we find that it is the sum of two: 1) switching downtime ($T_{\mathrm{down}}$), during which a workload stalls while its CUDA context is recreated and its data is reloaded, and 2) drain time ($T_{\mathrm{drain}}$), spent waiting for submitted LLM kernels to finish. Note that $T_{\mathrm{drain}}$ delays both workloads: until the LLM kernels launched under the old quota finish, the PHY cannot use the SMs that it gains, and the LLM cannot move to its new quota. In Figs.~\ref{fig:switch_latency_phy} and \ref{fig:switch_latency_llm}, we observe that $T_{\mathrm{down}}$ dominates in CAORA and YYR. Beaver eliminates most $T_{\mathrm{down}}$ yet still overruns by $T_{\mathrm{drain}}$.

\subsubsection{$T_\mathrm{down}$}
Because MIG and MPS bind SM quotas to CUDA contexts and memory (\S\ref{sec:quota-switch}), CAORA and YYR destroy and recreate contexts on every switch. Rebuilding contexts and reloading data incur an average $T_{\mathrm{down}}$ of 1.5--1.9~s (over a thousand slots) for the PHY (Fig.~\ref{fig:switch_latency_phy}) and 10.4--12.1~s (over ten thousand slots to reload model weights) for the LLM in CAORA-1s and YYR-90 (Fig.~\ref{fig:switch_latency_llm}). Note that the LLM of CAORA-5m has $T_{\mathrm{drain}}$ but no $T_{\mathrm{down}}$ as it switches only once (\S\ref{discussion}). Beaver keeps the average $T_{\mathrm{down}}$ below 24~$\mu$s for both workloads via pre-created green contexts, well within a slot.

\subsubsection{$T_\mathrm{drain}$}\label{sec:2:drain}
Every framework incurs $T_{\mathrm{drain}}$ as launched GPU kernels cannot be preempted (\S\ref{sec:airan}): in-flight LLM kernels hold their SMs until completion, delaying both the PHY's full new quota (Fig.~\ref{fig:switch_latency_phy}) and the LLM's switching (Fig.~\ref{fig:switch_latency_llm}). YYR-99 has no $T_{\mathrm{drain}}$, even for the PHY, as its LLM launches no kernel. In the others, the average $T_{\mathrm{drain}}$ is 3.3--10.8~ms, several times the slot duration.

$T_{\mathrm{drain}}$ is this long because serving engines submit all kernels of a decode step at once (CUDA graph) rather than one by one \cite{vllm_cuda_graphs}, so $T_{\mathrm{drain}}$ lasts until the entire graph finishes. Fig.~\ref{fig:kernel_duration} shows how long a CUDA graph and the longest kernel of Llama~2 7B take as the LLM gets more SMs. 

Even with all SMs, the CUDA graph takes 10.4~ms at the median, which is over ten slots. Submitting kernels individually does not suffice either, as the longest kernel still exceeds 1~ms with 48~SMs or fewer. Note that Beaver starts the PHY before $T_{\mathrm{drain}}$ finishes \cite{beaver}, running the PHY on only part of its new quota while in-flight LLM kernels hold the rest; such slots cause 93.3\% of Beaver's deadline violations. Thus, $T_{\mathrm{down}}$, $T_{\mathrm{drain}}$, or both make every SOTA switching overrun, which lowers both PHY reliability and LLM throughput.

\subsection{Cause 2: Protective Throttling}
\label{sec:motivation:c2}
Even if every switching finished in time, the LLM is frequently throttled. In particular, to protect the PHY, SOTA frameworks throttle the LLM via 1) oversized quotas or 2) runtime LLM pauses.

\subsubsection{Oversized quotas.}
Fig.~\ref{fig:overallocation_value_mo} shows each framework's PHY quota normalized to the slot's PHY floor. CAORA and YYR allocate 6.2--19.5$\times$ the PHY floor because they hold one quota across a five-minute or 1~s window despite wide slot-to-slot variation in the amount of data. Sizing for the heaviest slot leaves excess SMs idle in lighter slots, hurting LLM throughput.\footnote{Even with large quota, CAORA still misses deadlines. MIG sets the quota by separate instances, and PHY kernel can run on only one of them \cite{nvidia_mig}, so the PHY cannot use its whole quota at once. This causes over half of CAORA-5m's violations.}

\subsubsection{Runtime LLM pause.}
Beaver determines quotas per slot, which lowers its allocation to 2.2$\times$ the PHY floor (Fig.~\ref{fig:overallocation_value_mo}). However, Beaver models only the execution of the PHY that runs alone \cite{beaver}, so its quota does not reflect how much the PHY slows down when it uses the GPU together with the LLM. In our experiments, giving the PHY its exact PHY floor while running the LLM beside it causes 0.88\% of TBs to miss the deadline, which is hundreds of times the 0.001\% limit. Unable to size quotas for co-execution of the PHY and the LLM, Beaver pauses the LLM before memory-intensive operations during memory-critical PHY phases (\S\ref{sec:quota-switch}), which stalls the LLM for 18.2\% of the time and caps its throughput at 68\% of ideal (\S\ref{sec:motivation:overview}). Even so, the PHY remains vulnerable because memory requests already issued by running LLM kernels cannot be canceled (\S\ref{sec:2:drain}).

\subsection{Summary}\label{sec:motivation:summary}
Quota switching overrun and protective throttling prevent SOTAs from meeting both requirements. Our goals are 1) finishing every switching before its slot begins with near-zero $T_{\mathrm{down}}$ and $T_{\mathrm{drain}}$, and 2) right-sizing each slot's quota for co-execution without oversized quotas or runtime LLM pauses.

%% file: 04_design.tex
\begin{figure}[t]
  \centering
  \captionsetup{justification=centering}
  \begin{minipage}[t]{0.68\textwidth}
    \centering
    \includegraphics[width=\linewidth]{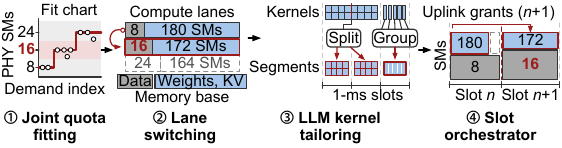}
    \caption{Workflow of Glare.}
    \label{fig:glare_overview}
    \Description{Overview of Glare: joint quota fitting, quota-lane switching, LLM kernel tailoring, and the slot orchestrator.}
  \end{minipage}\hfill
  \begin{minipage}[t]{0.31\textwidth}
    \centering
    \raisebox{8pt}{\includegraphics[width=0.85\linewidth]{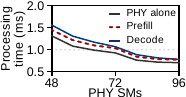}}
    \caption{Possibility of fit quota.}
    \label{fig:fit_observation}
  \end{minipage}
\end{figure}

\section{Glare Design}\label{sec:design}

Fig.~\ref{fig:glare_overview} shows the workflow of Glare. First, to eliminate protective throttling, ``joint quota fitting'' profiles the PHY alongside the LLM offline to find per-slot quotas that absorb the slowdown that the LLM causes to the PHY without pausing the LLM (\circled{1} in Fig.~\ref{fig:glare_overview}, \S\ref{sec:profiler}). Next, to eliminate quota switching overrun, Glare makes both $T_{\mathrm{down}}$ and $T_{\mathrm{drain}}$ near zero. For $T_{\mathrm{down}}$, ``lane switching'' separates each workload's context into a persistent memory base and pre-created compute lanes of different SM quotas, so a switching only redirects kernels to another lane without recreating contexts (\circled{2}, \S\ref{sec:skeleton_pairs}). For $T_{\mathrm{drain}}$, ``LLM kernel tailoring'' reshapes LLM's kernels into ``segments'' shorter than a slot (\circled{3}, \S\ref{sec:LLM segments}). Then, at run time, the ``slot orchestrator'' switches lanes for every slot and issues the segments so that the in-flight LLM work finishes before the switching (\circled{4}, \S\ref{sec:controller}).

\subsection{Joint Quota Fitting}
\label{sec:profiler}
Joint quota fitting right-sizes the PHY quota per slot so that the PHY meets its 1~ms deadline. It builds on our finding that an appropriate SM quota absorbs the slowdown caused by the co-running LLM. Fig.~\ref{fig:fit_observation} shows the processing time of a slot whose PHY floor is 64 SMs as representative. The time is measured as its PHY quota grows, when the PHY runs alone (gray) and when the LLM (Llama~2 13B) runs prefill (red) or decode (blue) on the remaining SMs.
We use one-day trace for this analysis. At every quota, the PHY is slower with the LLM than alone, in both phases. So, the PHY floor, with which the PHY alone meets the deadline, is not enough with the LLM. However, with 80~SMs, only 25\% more than the PHY floor, the processing time with the LLM also drops below 1~ms in both phases. That is, the PHY can meet the deadline even with the LLM, if each slot gets slightly more SMs than its PHY floor and this amount is chosen well. Such a quota exists for 99.24\% of all slots. The remaining 0.76\% need the entire GPU, and the LLM pauses only for them. We call the smallest quota that meets a slot's deadline under co-execution its ``fit quota.''

It may seem unexpected that more SMs help, as the slowdown can come from other GPU resources that the two workloads share, such as the L2 cache and memory bandwidth, and more SMs do not widen the resources. However, SMs beyond the PHY floor can absorb the co-run slowdown in the following ways. First, they shorten the compute-bound stages of the PHY (e.g., LDPC decoding), which leaves time slack for the stages that contention on the shared resources slows down. Second, every SM given to the PHY is taken from the LLM, which reduces the memory requests that the LLM burstly issues at once. The fit quota adds SMs to a slot only as much as its slowdown requires, so a slot with little slowdown gets a quota close to its PHY floor. Thus, Glare needs neither the window-wide over-allocation of CAORA and YYR nor the runtime LLM pauses of Beaver.

Deriving the fit quota from a model of the PHY alone, as the SOTA frameworks do (\S\ref{sec:gpu-partitioning}), is impractical because the slowdown depends on which PHY and LLM kernels overlap at the same moment, which varies across slots. Instead, Glare exploits the fact that an AI-and-RAN deployment serves a pre-configured target LLM (\S\ref{sec:airan}) and measures fit quotas directly alongside that LLM.

Still, profiling every possible PHY demand is prohibitive because TBs, PRBs, modulation orders, and CBs across cells (\S\ref{sec:airan}) form a vast number of combinations. Instead, Glare 1) reduces multi-factor PHY demand into a single ``demand index'' on a unified scale, 2) measures fit quotas for the demand indices in a representative trace, and 3) builds an offline lookup table, the ``fit chart,'' to map any runtime demand index to a safe quota.

\noindent\textbf{Demand index.}
The demand index $z$ expresses the multi-factor PHY demand of a slot as one value, by converting the factors into computational load and summing it. Specifically, the PHY processes each TB $i$ in two stages: baseband processing (channel estimation, equalization, and demapping) and LDPC decoding. From standard complexity formulations~\cite{3gpp_coding}, baseband load scales with the number of modulated bits, $r_i Q_i$, where $r_i$ is TB $i$'s PRB count and $Q_i$ is its modulation order. In LDPC decoding, each iteration updates every edge of its parity-check matrix across all $C_i$ CBs of TB $i$. Here, the number of iterations is not known before the slot, as it varies with channel conditions. For reliability, Glare takes the largest load that the TB can cause, so it evaluates LDPC decoding at the fixed maximum iteration count $N$, giving $w_i = e_i C_i N$ edge updates, where $e_i$ is the edge count per CB. Summing both loads over all TBs across all cells gives $z$:
\begin{equation}
\label{eq:demand_index}
z = \textstyle\sum_i (w_i + \lambda r_i Q_i),
\end{equation}
where $\lambda$ weights baseband load ($r_i Q_i$) relative to LDPC edge updates ($w_i$) to reflect their GPU execution costs. 
Glare tunes $\lambda$ offline via a logarithmic grid search minimizing over-allocation on the profiled demands below so that fit quotas grow with $z$ as consistently as possible. 

\noindent\textbf{Measuring fit quotas.} 
Next, the quota profiler decides the fit quota of each distinct PHY demand in a representative trace. Because multiple distinct PHY demands in the trace can map to the same $z$, the profiler replays all of them and records the largest fit quota as $y_z$ for reliability. We use a one-day trace from Madrid trace~\cite{traffictrace}, the shortest duration that captures a full diurnal traffic cycle from off-peak to peak hours~\cite{paul2011understanding}.%

In practice, GPUs allocate SMs in fixed multiples (e.g., steps of 8~SMs on our RTX PRO 6000, \S\ref{sec:motivation:setup}). So, the profiler tests only these discrete ``quota levels'' up to the full GPU while running the target LLM on the remaining SMs. While GPU execution and resource usage remain consistent within prefill and across individual decode steps for a given context length \cite{vidur}, prefill and decode differ from each other (\S\ref{sec:airan}), and the PHY cannot know in advance which phase it will overlap with at run time. For each PHY demand, the profiler therefore tests each quota level alongside prefill and alongside a decode step separately, both at the maximum context length configured for the LLM, which is the worst case for the PHY, taking the larger of the two minimum quotas that meet the 1~ms deadline as the fit quota.

\noindent\textbf{Fit chart.}
Lastly, the fit chart aggregates the profiled $(z', y_{z'})$ pairs into a lookup table that maps any $z$ value to a quota level $q(z)$ that satisfies PHY reliability. Because $z$ bounds computational load rather than exact kernel latency, required quotas are not strictly monotonic in $z$: a smaller index can occasionally need a higher quota due to specific TB shapes, and an unseen runtime index can need the quota of a slightly larger profiled index. To handle both safely, the fit chart assigns index $z$ the largest fit quota among all profiled indices up to $(1 + m)z$:
\begin{equation}
\label{eq:quota_map}
q(z) = \max\{y_{z'} \mid z' \le (1 + m)z\},
\end{equation}
where $m \ge 0$ is a proportional margin. If $z = 0$ or falls below all profiled indices, $q(z)$ returns the minimum quota level, and if $z$ exceeds all profiled indices, it returns the full GPU; thus, $q(z)$ always outputs a valid quota level. Even with $m = 0$, $q(z)$ gives every profiled index at least its measured fit quota, as it is non-decreasing in $z$. Setting $m > 0$ further protects unprofiled runtime demands that require more SMs than profiled demands with similar indices.

Glare scales $z$ proportionally by $(1 + m)$ rather than adding a constant offset, which would over-provision lightly loaded slots. Glare chooses $m$ offline as the smallest margin with which the fit chart also covers profiled demands that were left out when building it (Appendix \ref{sec:eval:impl}).

\begin{wrapfigure}{r}{0.45\columnwidth}
  \centering
  \includegraphics[width=\linewidth]{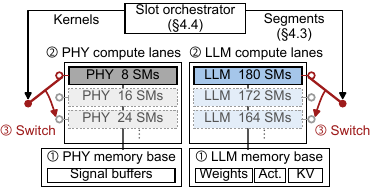}
  \caption{Lane switching structure.}
  \label{fig:quota_lane}
\end{wrapfigure}

\subsection{Lane Switching}\label{sec:skeleton_pairs}
We find that $T_{\mathrm{down}}$ stems from how GPUs couple SM partitioning with GPU memory management (\S\ref{sec:gpu-partitioning}). As a single context handles both an SM quota and the application's GPU memory space together, changing the quota at run time forces the PHY and the LLM to destroy and re-initialize their entire memory states alongside the SM quotas, which typically takes $>$1~ms (\S\ref{sec:motivation:c1}).

Lane switching breaks this coupling based on two ideas. First, a workload's GPU data does not depend on its SM quota. For example, the LLM's weights and KV cache are identical under 8~SMs or the whole GPU. So, its GPU memory can remain intact across switches. Second, a context occupies SMs only while it is activated to run kernels, which allows contexts holding preset SM quotas to stand by without consuming SMs until activated.
Specifically, Glare keeps the PHY and the LLM separate and splits each workload's context into 1) a single ``memory base'' for persistent data and 2) multiple ``compute lanes'' for different SM quotas (Fig.~\ref{fig:quota_lane}). Each workload's memory base \circled{1} holds all persistent GPU data---RAN signal buffers for the PHY, and model weights, inter-layer activation buffers, and the KV cache for the LLM. It executes no kernels and is never destroyed across quota switches. 

Note that Glare thus differs from GC that forces the PHY and the LLM into a single context and shared address space (\S\ref{sec:quota-switch}). At run time, once the fit chart (\S\ref{sec:profiler}) gives the required quotas, the slot orchestrator (\S\ref{sec:controller}) issues each workload's kernels into the CUDA stream of its matching compute lane, reading and writing the memory base in place while all other lanes stay idle. Thus, switching quotas only redirects subsequent kernels to another lane without deleting or reloading data \circled{3}.

\noindent\textbf{Sharing GPU memory.}
At initialization, Glare divides GPU memory once and allocates it to the PHY and the LLM. Specifically, the pre-created compute lanes allocate the memory for maintaining their streams, context state, and the temporary buffers for kernels. Next, from the remainder, Glare reserves space for the PHY memory base \circled{1} first for reliability, matching the fixed RAN signal buffer footprint from the cell and channel configuration. Then, Glare sets the remaining memory as the upper limit of the LLM memory base \circled{1}: it places model weights and fixed activation buffers and pre-allocates KV cache pool \cite{kwon2023pagedattention}, whose size the operator configures within this limit. After this, Glare maps each workload's memory base to all of its compute lanes (Appendix \ref{sec:eval:implementation}), which avoids remapping delays at run time. At run time, the persistent memory bases never resize: LLM requests reuse blocks in the KV cache pool, while compute lanes allocate only transient per-kernel scratch space that is reclaimed when each kernel finishes.

\noindent\textbf{Activating lanes.}
When switching compute lanes, in-flight kernels are never migrated: already-issued kernels finish in their original lane, and only newly issued kernels run in the new lane. Both workloads continue without checkpointing or state restoration because compute lanes hold no execution progress---intermediate results remain in the memory base \circled{1}. So, Glare issues kernels to each lane so that they finish within a slot, which we explain in \S\ref{sec:LLM segments}.

\noindent\textbf{Number of lanes.}
Glare does not keep a compute lane for every quota level. The joint quota fitting profiles every quota level (\S\ref{sec:profiler}), but the fit chart $q(z)$ returns only some of them: by Eq.~\eqref{eq:quota_map}, $q(z)$ is always one of the profiled fit quotas $y_{z'}$, the minimum quota level, or the full GPU, and this set is fixed once the fit chart is built. So, no slot receives a quota outside this set at run time, even for $z$ that the profiling has not seen, and Glare creates compute lanes only for these levels at startup.

\subsection{LLM Kernel Tailoring}
\label{sec:LLM segments}

\begin{figure}[t]
    \centering
    \captionsetup[sub]{skip=1pt}
    \begin{subfigure}[b]{0.32\textwidth}\centering\includegraphics{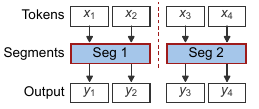}\caption{Per requests (tokens)}\label{fig:ks_requests}\end{subfigure}\hfill
    \begin{subfigure}[b]{0.32\textwidth}\centering\includegraphics{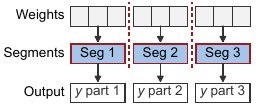}\caption{Per weight matrix}\label{fig:ks_weights}\label{fig:kernel_splitting_ind}\end{subfigure}\hfill
    \begin{subfigure}[b]{0.32\textwidth}\centering\includegraphics{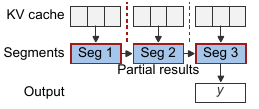}\caption{Per preceding tokens}\label{fig:ks_pre_tokens}\label{fig:kernel_splitting_dep}\end{subfigure}
    \caption{Examples of splitting long kernels: per 1) the requests (tokens) that it processes, 2) the weight matrix that it uses, and 3) the preceding tokens that it reads.}
    \label{fig:kernel_splitting}
\end{figure}

$T_{\mathrm{drain}}$ happens because what the LLM has issued to the GPU cannot be preempted and runs longer than a slot (\S\ref{sec:2:drain}). Thus, LLM kernel tailoring reshapes the execution of the LLM into ``segments.'' A segment is the unit of LLM execution that Glare issues to the GPU at once, and it is sized to finish within ``slot budget''---empirically set to 85\% of the 1~ms slot (0.85~ms) to cover segment issue delay and run-time variance (sensitivity analysis in \S\ref{sec:eval:sensitivity}). How to form a segment depends on the LLM quota, because a kernel runs slower with fewer SMs: under a small quota, even a single kernel can outlast a slot (\S\ref{sec:2:drain}), whereas under a large quota, many kernels take only a small part of a slot. So, Glare measures the run time of every kernel across all quota levels during the offline profiling of joint quota fitting (\S\ref{sec:profiler}), which already runs the LLM at every quota level, and profiles candidate splits only for kernels that exceed the slot budget. Then, for each quota level of each LLM compute lane, Glare 1) splits a kernel that exceeds the slot budget into several segments and 2) groups consecutive short kernels into one segment within the slot budget.

\noindent\textbf{Splitting long kernels.}
The segments of a split kernel together have to produce the same output as the original kernel. So, Glare divides a kernel only along what makes it long and can be divided without changing the output. An LLM kernel can be long for three reasons: it 1) processes many tokens at once (e.g., all the tokens of a prompt in prefill), 2) multiplies the vector of each token by a large weight matrix (e.g., the LM head, which scores every token in the vocabulary and thus uses the largest matrix of the model \cite{llama2,deepseekllm}), or 3) reads many preceding tokens for each token (attention). Fig.~\ref{fig:kernel_splitting} shows how Glare divides each of them.

In the first two cases, the segments are independent of one another. For the tokens (Fig.~\ref{fig:ks_requests}), a kernel can compute the output vector of each token separately, without using the output vectors of the other tokens. So, each segment can compute the output vectors of one chunk of tokens \cite{agrawal2024sarathi}, as segment~1 does for $y_1$ and $y_2$ and segment~2 for $y_3$ and $y_4$. For the weight matrix (Fig.~\ref{fig:ks_weights}), each element of the output vector is computed from only one column of the matrix. So, each segment multiplies the input vector by one chunk of columns and produces its part of the output vector.

In the third case, the segments depend on one another (Fig.~\ref{fig:ks_pre_tokens}). Attention computes the output of a token as a weighted sum over the KV cache of the preceding tokens (\S\ref{sec:airan}). Each segment reads the KV cache of one chunk of preceding tokens. However, the weights have to sum to one over all the preceding tokens, so a segment that reads only one chunk cannot complete the output. Thus, each segment combines its chunk with the partial result of the previous one, and the last segment produces the normalized output. This follows the online softmax \cite{milakov2018online}, which still gives the same output as the original kernel.

Glare applies the three in order, always using the largest chunks with which a segment fits within a slot, as every segment adds launch overhead (\S\ref{sec:airan}). It first divides by tokens; only when even a single token does not fit does Glare further divide the computation for each token---by columns for a matrix product or by preceding tokens for attention.

\noindent\textbf{Grouping short kernels.}
Under a large LLM quota, many kernels take far less than a slot. Issuing them one by one pays launch overhead for every kernel, whereas issuing a whole decode step as one CUDA graph outlasts a slot (\S\ref{sec:2:drain}). Instead, Glare gathers consecutive short kernels in their computation order as long as the sum of their measured run times fits within a slot, and records each group as a CUDA-graph segment. Glare prepares these graphs in advance for each LLM compute lane, as the kernels that fit in one segment differ across quota levels.

\noindent\textbf{Segment run times.}
In every LLM compute lane, every kernel now belongs to a segment (a kernel that fits within the slot budget alone, but not with its neighbors, becomes a segment by itself). So, LLM execution becomes a sequence of segments that each finish within the slot budget, enabling the slot orchestrator (\S\ref{sec:controller}) to finish in-flight LLM work before a switching and eliminate $T_{\mathrm{drain}}$. Note that the segments are bounded by the slot budget but do not have the same run time, even at the same quota level. For example, when a kernel is split by tokens, the last segment has only the remaining tokens and finishes sooner, and each group of short kernels has different kernels (\S\ref{sec:eval:segments}).

\subsection{Slot Orchestrator}\label{sec:controller}
With compute lanes pre-created (\S\ref{sec:skeleton_pairs}) and LLM kernels reshaped into segments of known run times per quota (\S\ref{sec:LLM segments}), the slot orchestrator runs both workloads in every slot. For slot $n$, we denote the fit quota for the PHY by $c(n)$ and the number of SMs of the GPU by $S$. The LLM quota of slot $n$ is $S - c(n)$. The orchestrator runs the following three steps in every slot.

\noindent\textbf{Step 1: Determining the quota one slot ahead.}
The orchestrator can determine the quota of a slot before the slot begins, because the uplink grants announce the TBs of the next slot in advance (\S\ref{sec:airan}). So, when slot $n$ begins, it extracts slot $n{+}1$'s demand from its uplink grants, computes its demand index (Eq.~\eqref{eq:demand_index}), and looks up the fit quota $c(n{+}1)$ in the fit chart (Eq.~\eqref{eq:quota_map}); $c(1)$ is obtained likewise before slot $1$. Thus, during slot $n$, the orchestrator has both $c(n)$ and $c(n{+}1)$ for Step~3.

\noindent\textbf{Step 2: Issuing the PHY and the LLM within the slot.}
Then, the orchestrator issues slot $n$'s PHY kernels to the PHY compute lane of $c(n)$, which finish within 1~ms with the fit quota from \S\ref{sec:profiler}. Concurrently, it issues the next LLM segments in inference order to the LLM compute lane of $S - c(n)$, adding segments only while their cumulative profiled run time stays within the slot budget (\S\ref{sec:LLM segments}). As a result, no LLM segment is running when slot $n{+}1$ begins, so slot $n{+}1$'s PHY claims all $c(n{+}1)$~SMs immediately and starts on its compute lane with zero $T_{\mathrm{drain}}$.

\begin{figure}[t]
    \centering
    \begin{subfigure}[b]{0.32\textwidth}\centering\includegraphics{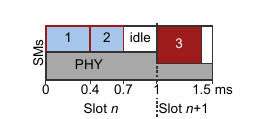}\caption{Without pre-issue}\label{fig:orchestrator_example_a}\label{fig:preissue_without}\end{subfigure}\hfill
    \begin{subfigure}[b]{0.32\textwidth}\centering\includegraphics{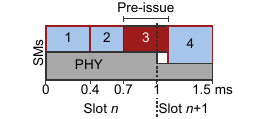}\caption{With pre-issue}\label{fig:orchestrator_example_b}\label{fig:preissue_with}\end{subfigure}\hfill
    \begin{subfigure}[b]{0.32\textwidth}\centering\includegraphics{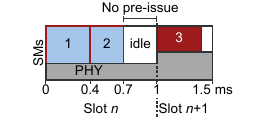}\caption{LLM quota shrinks}\label{fig:orchestrator_example_c}\label{fig:preissue_shrink}\end{subfigure}
    \caption{Issuing LLM segments in slot $n$.}
    \label{fig:orchestrator_example}
\end{figure}

\noindent\textbf{Step 3: Using the remaining time.}
Because segments vary in run time (\S\ref{sec:LLM segments}), the segments issued in Step 2 cannot fill the 1~ms slot exactly. Fig.~\ref{fig:orchestrator_example} shows slot $n$ (0--1~ms) and slot $n{+}1$, where the gray area is the PHY quota and numbered boxes are LLM segments in inference order, assuming segments 1, 2, and 3 take 0.4, 0.3, and 0.4~ms. In Fig.~\ref{fig:orchestrator_example_a}, Step~2 issues segments~1 and 2 (blue, finishing at 0.7~ms), whereas segment~3 (red) does not fit in the remaining 0.3~ms as it would finish at 1.1~ms; deferring segment~3 to slot $n{+}1$ leaves 0.7--1~ms idle for the LLM.

The orchestrator fills the idle time via ``pre-issue'' whenever the LLM quota does not decrease in slot $n{+}1$, i.e., $c(n{+}1) \le c(n)$. In Fig.~\ref{fig:orchestrator_example_b}, segment~3 (red) is pre-issued right after segment~2 at 0.7~ms on slot $n$'s LLM lane of $S - c(n)$, removing the 0.3~ms idle gap and keeping the LLM 0.3~ms ahead of Fig.~\ref{fig:orchestrator_example_a}. Because every segment is shorter than a slot (\S\ref{sec:LLM segments}), segment~3 finishes within slot $n{+}1$ (at 1.1~ms), after which segment~4 (blue), which can finish before slot $n{+}2$, is issued immediately to the LLM lane of $S - c(n{+}1)$. Because $c(n{+}1) \le c(n)$, the LLM gives no SMs to the PHY at 1~ms, so slot $n{+}1$'s PHY already has all $c(n{+}1)$~SMs secured and starts with zero $T_{\mathrm{drain}}$.

Conversely, when the LLM quota shrinks ($c(n{+}1) > c(n)$, Fig.~\ref{fig:orchestrator_example_c}), slot $n{+}1$'s PHY needs SMs used by the LLM in slot $n$. Pre-issuing segment~3 on $S - c(n)$ would hold those SMs past 1~ms and incur $T_{\mathrm{drain}}$ for the PHY. Thus, the orchestrator performs no pre-issue, leaving 0.7--1~ms idle so that the PHY claims all $c(n{+}1)$~SMs at once at 1~ms with zero $T_{\mathrm{drain}}$, while segment~3 (red) starts at 1~ms on the smaller lane of $S - c(n{+}1)$.

%% file: 05_evaluation.tex
\section{Evaluation}
\label{implementation_and_evaluation}
We implement Glare in C++/CUDA and Python on NVIDIA AI Aerial \cite{nvidia_aerial} and PyTorch/vLLM \cite{pytorch} (Appendix~\ref{sec:eval:implementation}), and evaluate it on the testbed of \S\ref{sec:motivation:setup}.

\subsection{Experiment Setup}
\label{sec:eval:setup}
\noindent\textbf{Workloads.}
For the PHY, we use two 30-minute periods of the uplink workload (\S\ref{sec:motivation:setup}): the busiest period (highest mean PHY demand) and the typical period (mean PHY demand closest to the daily mean).
For the LLM, we run three base models serving TeleQnA prompts \cite{maatouk2025teleqna}: Llama~2 7B, Llama~2 13B \cite{llama2}, and DeepSeek LLM 7B (DeepSeek 7B) \cite{deepseekllm}.

\noindent\textbf{Comparison.}
We compare Glare against CAORA-5m, CAORA-1s, YYR-90, YYR-99, and Beaver (\S\ref{sec:motivation:setup}). Note that a MIG instance of CAORA does not have enough memory to load Llama~2 13B. So, for CAORA, we report only the results of Llama~2 7B and DeepSeek 7B.

\noindent\textbf{Evaluation items.}
We conduct five sets of experiments:
\begin{itemize}[leftmargin=*, topsep=0pt]
  \item Main results (\S\ref{sec:eval:main}): We measure the PHY deadline violation rate and LLM throughput. We also analyze the distributions of slot processing time and LLM throughput.
  \item Quota switching overrun (\S\ref{sec:eval:switch_overrun}): We measure the distributions of $T_{\mathrm{down}}$ and $T_{\mathrm{drain}}$ of the PHY and the LLM and total switching latency to verify whether Glare solves the quota switching overrun.
  \item Protective throttling (\S\ref{sec:eval:throttling}): To check whether Glare solves the protective throttling, we measure 1) PHY over-allocation, defined as the allocated quota normalized to each slot's standalone PHY floor and 2) the LLM pause (idle) ratio, the fraction of serving time that is idle in the LLM.
  \item Component and parameter analysis (\S\ref{sec:eval:ablation}): First, we validate the run-time distribution of tailored segments (\S\ref{sec:LLM segments}). Second, we evaluate sensitivity to margin $m$ (\S\ref{sec:profiler}) and slot budget (\S\ref{sec:LLM segments}).
  \item Overhead (\S\ref{sec:eval:overhead}): We evaluate the GPU memory usage and the profiling time of Glare.
\end{itemize}
We repeat every experiment at least five times until the results are stable.

\subsection{Main Results}\label{sec:eval:main} 
\newsavebox{\evallabbox}
\newsavebox{\evallegbox}
\newlength{\figTW}
\newlength{\evaltop}%

\begin{figure*}[t]
  \centering
  \setlength{\figTW}{\textwidth}
  \captionsetup{skip=2pt}
  \captionsetup[sub]{skip=1pt}
  \sbox{\evallabbox}{\includegraphics[width=0.52\figTW]{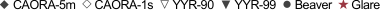}}%
  \sbox{\evallegbox}{\includegraphics[width=0.28\figTW]{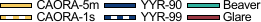}}%
  \setlength{\evaltop}{\ht\evallabbox}%
  \ifdim\ht\evallegbox>\evaltop\setlength{\evaltop}{\ht\evallegbox}\fi
  \begin{minipage}[c]{0.63\figTW}
    \vspace{0pt}\centering
    \vspace{\dimexpr\evaltop-\ht\evallabbox\relax}%
    \usebox{\evallabbox}
    \par\vspace{2pt}
    \begin{subfigure}[b]{0.31\linewidth}
      \centering
      \includegraphics[width=\linewidth]{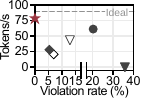}
      \caption{Llama 2 7B}
      \label{fig:main-busiest-llama2-7b}
    \end{subfigure}\hfill
    \begin{subfigure}[b]{0.31\linewidth}
      \centering
      \includegraphics[width=\linewidth]{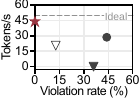}
      \caption{Llama 2 13B}
      \label{fig:main-busiest-llama2-13b}
    \end{subfigure}\hfill
    \begin{subfigure}[b]{0.31\linewidth}
      \centering
      \includegraphics[width=\linewidth]{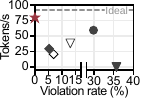}
      \caption{DeepSeek 7B}
      \label{fig:main-busiest-deepseek-7b}
    \end{subfigure}
    \par\vspace{\dimexpr 2pt+0.01324\figTW\relax}
    \begin{subfigure}[b]{0.31\linewidth}
      \centering
      \includegraphics[width=\linewidth]{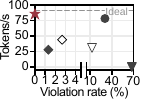}
      \caption{Llama 2 7B}
      \label{fig:main-typical-llama2-7b}
    \end{subfigure}\hfill
    \begin{subfigure}[b]{0.31\linewidth}
      \centering
      \includegraphics[width=\linewidth]{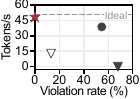}
      \caption{Llama 2 13B}
      \label{fig:main-typical-llama2-13b}
    \end{subfigure}\hfill
    \begin{subfigure}[b]{0.31\linewidth}
      \centering
      \includegraphics[width=\linewidth]{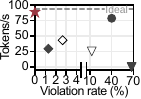}
      \caption{DeepSeek 7B}
      \label{fig:main-typical-deepseek-7b}
    \end{subfigure}
    \caption{\textbf{Main results}: PHY reliability (x-axis) and LLM throughput (y-axis) in the busiest period (a--c) and typical period (d--f).}
    \label{fig:eval-main}
  \end{minipage}\hfill
  \begin{minipage}[c]{0.35\figTW}
    \vspace{0pt}\centering
    \vspace{\dimexpr\evaltop-\ht\evallegbox\relax}%
    \usebox{\evallegbox}
    \par\vspace{\dimexpr 2pt+0.00138\figTW\relax}%
    \begin{subfigure}[b]{\linewidth}
      \centering
      \includegraphics[height=0.15030\figTW]{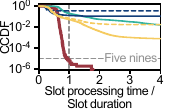}%
      \caption{Slot processing time (CCDF)}
      \label{fig:slot-ccdf-llama-2-7b}
    \end{subfigure}
    \par\vspace{\dimexpr 2pt+0.00050\figTW\relax}%
    \begin{subfigure}[b]{\linewidth}
      \centering
      \includegraphics[height=0.13134\figTW]{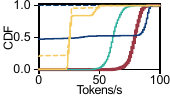}%
      \caption{LLM throughput (CDF)}
      \label{fig:token-cdf-llama-2-7b}
    \end{subfigure}
    \caption{\textbf{Main results}: distributions.}
    \label{fig:eval-dist}
  \end{minipage}
\end{figure*}

\noindent\textbf{PHY reliability and LLM throughput.} Fig.~\ref{fig:eval-main} shows the deadline violation rate and LLM throughput for the six cases in the busiest (Figs.~\ref{fig:main-busiest-llama2-7b}--\ref{fig:main-busiest-deepseek-7b}) and typical (Figs.~\ref{fig:main-typical-llama2-7b}--\ref{fig:main-typical-deepseek-7b}) periods; upper-left is better. Glare is the only framework that satisfies 99.999\% PHY reliability while achieving the highest LLM throughput in every case. 
Out of $1.8\times 10^6$ slots per period, Glare misses the deadline in only 0--7 slots across the six cases (at least 99.9996\%). The rare misses occur only when unseen TB combinations slightly exceed the $(1+m)$ margin under co-run variance. In contrast, other SOTAs miss 1.3--68.2\% of slots, exceeding the limit by over three orders of magnitude.

Glare also generates 1.1--3.85$\times$ as many tokens/s as the baselines: 1.82--3.85$\times$ as many as CAORA and YYR-90 and 1.1--1.54$\times$ as many as Beaver, whereas YYR-99 generates none. Glare achieves 91.5\% of the ideal throughput (dashed lines, defined in \S\ref{sec:motivation:overview}) on average across the six cases, which is 7.71$\times$, 7.31$\times$, 7.52$\times$, and 3.19$\times$ closer to the ideal than CAORA-5m, CAORA-1s, YYR-90, and Beaver.

\noindent\textbf{Distributions.}
\label{sec:eval:analysis}
We now analyze the detailed distributions of slot processing time and LLM throughput for Llama~2 7B in the busiest period as a representative case. Fig.~\ref{fig:slot-ccdf-llama-2-7b} plots the complementary cumulative distribution function (CCDF) of slot processing time normalized to the 1 ms deadline, with a log-scale y-axis. The vertical and horizontal dashed gray lines mark the deadline ($x = 1$) and the five-nines target ($y = 10^{-5}$), so curves closer to the lower-left are better. Only Glare falls below $10^{-5}$ at $x = 1$, meaning that $>$99.999\% of its slots meet the deadline.

The curves of YYR and CAORA flatten out on the right because the PHY stalls during $T_{\mathrm{down}}$, so the slots in the meantime miss the deadline. They account for up to 35.7\% of slots. CAORA's curve also falls slowly for the slots it does process, as a PHY kernel can run on only one MIG instance and thus cannot use its whole quota at once (\S\ref{sec:motivation:c2}). Beaver does not restart the PHY, so its curve has no flat tail and keeps falling. However, it still misses deadlines, as the PHY can use its full quota only after $T_{\mathrm{drain}}$.

Fig.~\ref{fig:token-cdf-llama-2-7b} shows the cumulative distribution function (CDF) of per-second LLM throughput over the period. Further right is better. Glare sustains 73--85~tokens/s in 80\% of the period, as it finishes every quota switching without any reload and fits every quota to its slot without LLM pauses. In contrast, CAORA-1s and YYR generate no tokens in 21.2--100\% of seconds (the height of the curves at $x = 0$), as the LLM stalls during $T_{\mathrm{down}}$.\footnote{Between reloads, YYR-90 briefly exceeds 85~tokens/s, but only because its 90\% reliability target gives the PHY a smaller quota, at the cost of 13.5\% deadline violations.} CAORA-5m and Beaver have no such stalls but mostly stay below 51 and 59~tokens/s, due to protective throttling: oversized quotas leave excess SMs idle in CAORA-5m, and runtime LLM pauses stall the LLM in Beaver.

\subsection{Quota Switching Overrun}
\label{sec:eval:switch_overrun}

\begin{figure*}[t]
  \centering
  \captionsetup{skip=2pt}
  \captionsetup[sub]{skip=1pt}
  \newcommand{\evH}{2.47cm}%
  \includegraphics[width=0.8\textwidth]{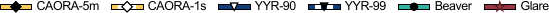}
  \par\vspace{2pt}
  \begin{minipage}[b]{0.63\textwidth}
    \centering
    \begin{subfigure}[b]{0.31\linewidth}
      \centering
      \includegraphics[height=\evH]{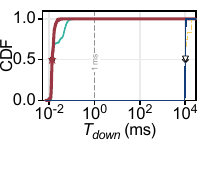}
      \caption{$T_{\mathrm{down}}$}
      \label{fig:eval_tdown}
    \end{subfigure}\hfill
    \begin{subfigure}[b]{0.31\linewidth}
      \centering
      \includegraphics[height=\evH]{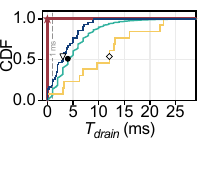}
      \caption{$T_{\mathrm{drain}}$}
      \label{fig:eval_tdrain}
    \end{subfigure}\hfill
    \begin{subfigure}[b]{0.355\linewidth}
      \centering
      \includegraphics[height=\evH]{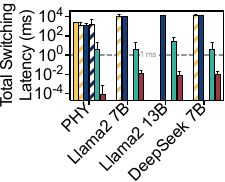}
      \caption{Switching latency}
      \label{fig:eval_total}
    \end{subfigure}
    \caption{\textbf{Quota switching overrun}.}
    \label{fig:eval_overrun}
  \end{minipage}\hfill
  \begin{minipage}[b]{0.34\textwidth}
    \centering
    \begin{subfigure}[b]{0.59\linewidth}
      \centering
      \includegraphics[height=\evH]{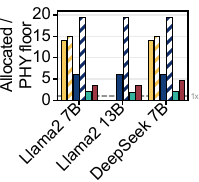}
      \caption{Oversized quotas}
      \label{fig:eval_overalloc}
    \end{subfigure}\hfill
    \begin{subfigure}[b]{0.40\linewidth}
      \centering
      \includegraphics[height=\evH]{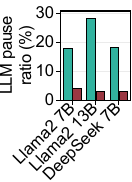}
      \caption{LLM pause}
      \label{fig:eval_llmpause}
    \end{subfigure}
    \caption{\textbf{Protective throttling}.}
    \label{fig:eval_throttling_fig}
  \end{minipage}
\end{figure*}

\noindent\textbf{\boldmath$T_{\mathrm{down}}$.}
Fig.~\ref{fig:eval_tdown} shows the CDF of the LLM's $T_{\mathrm{down}}$ per switching for Llama~2~7B in the busiest period as a representative case. We do not report CAORA-5m, which switches only once and thus has no distribution to plot, and YYR-99, whose LLM never runs (\S\ref{sec:motivation:c1}). Glare keeps $T_{\mathrm{down}}$ at 13.6~$\mu$s at the median (P50) and 25.7~$\mu$s at the 99th percentile (P99), far below the 1~ms slot. In contrast, CAORA-1s and YYR-90 stop the LLM for the P50 of 10.4~s, five orders of magnitude longer than Glare. Beaver shows a P50 similar to Glare's (13.5~$\mu$s) but a longer P99 (81.3~$\mu$s).

\noindent\textbf{\boldmath$T_{\mathrm{drain}}$.}
Next, Fig.~\ref{fig:eval_tdrain} shows the CDF of $T_{\mathrm{drain}}$ per switching for the same case. As above, we do not report CAORA-5m and YYR-99. Glare has zero $T_{\mathrm{drain}}$ in 99.999\% of switches, as LLM segments finish within the slot budget and the slot orchestrator skips pre-issue when the LLM quota shrinks. In contrast, the P50 $T_{\mathrm{drain}}$ of CAORA-1s, YYR-90, and Beaver is 12.1~ms, 3~ms, and 4~ms, respectively. In particular, Beaver removes $T_{\mathrm{down}}$ but starts the PHY without waiting for $T_{\mathrm{drain}}$, so the PHY runs on only part of its new quota for more than 1~ms in 86\% of switches.

\noindent\textbf{Total switching latency.} 
Lastly, Fig.~\ref{fig:eval_total} compares the quota switching latency, $T_{\mathrm{down}} + T_{\mathrm{drain}}$, of the PHY and the three LLMs in the busiest period. Bars show the P50 and whiskers show the P99. For the PHY, we show the results when it runs with Llama~2~7B. Only Glare stays far below the 1~ms slot in all cases: its P50 is 0.09~$\mu$s for the PHY and 9.1--13.6~$\mu$s for the LLMs, and its P99 is at most 25.7~$\mu$s. In contrast, every SOTA framework overruns the slot even at the P50. $T_{\mathrm{down}}$ dominates in CAORA and YYR, whose P50 is 1.4--2.8~s for the PHY and 10.4--14.1~s for the LLMs.

\subsection{Protective Throttling}\label{sec:eval:throttling} 

\noindent\textbf{Oversized quotas.}
First, Fig.~\ref{fig:eval_overalloc} shows the mean PHY quota in the busiest period, normalized to each slot's PHY floor (\S\ref{sec:motivation:c2}). CAORA and YYR allocate 6.2--19.5$\times$ the PHY floor, as they determine one quota across window and size it for the heaviest slot (\S\ref{sec:gpu-partitioning}). Beaver lowers this to 2--2.2$\times$ by determining the quota per slot. Glare allocates 3.5$\times$, 3.6$\times$, and 4.8$\times$ the PHY floor on Llama~2 7B, Llama~2 13B, and DeepSeek 7B, respectively, which is 1.6--2.3$\times$ Beaver's allocation. This is because the fit quota includes the SMs that absorb the slowdown that the co-running LLM causes to the PHY, whereas Beaver models only the PHY running alone and relies on runtime LLM pauses instead. Although Glare leaves fewer remaining capacity to the LLM than Beaver, it does not pause the LLM and thus achieves 1.1--1.54$\times$ the LLM throughput of Beaver (Fig.~\ref{fig:eval-main}).

\noindent\textbf{Runtime LLM pause.}
Next, Fig.~\ref{fig:eval_llmpause} shows the LLM pause (idle) ratio in the busiest period, i.e., the fraction of LLM serving time in which the LLM has pending requests but runs no kernel. To isolate protective throttling, we exclude $T_{\mathrm{down}}$ and $T_{\mathrm{drain}}$. We compare Glare with Beaver, the baseline that pauses the LLM at run time. Beaver pauses the LLM for 18.2\%, 28.4\%, and 18.5\% of the time on Llama~2 7B, Llama~2 13B, and DeepSeek 7B, respectively, as it holds the LLM whenever the PHY is in memory-critical phases. In contrast, Glare is idle for only 4.3\%, 3.4\%, and 3.1\% of the time. Glare's idle time has two sources: 1) the slot orchestrator skips pre-issue when the LLM quota shrinks, to keep $T_{\mathrm{drain}}$ at zero (2.5\%, 1.9\%, and 1.4\%), and 2) a segment finishes earlier than its profiled run time (run-time variance), leaving a short gap before the next segment is issued (1.8\%, 1.5\%, and 1.7\%).

\subsection{Component and Parameter Analysis}
\label{sec:eval:ablation}

\ifdefined\evGap\else\newlength{\evGap}\fi
\ifdefined\evTot\else\newlength{\evTot}\fi
\ifdefined\evAvail\else\newlength{\evAvail}\fi
\providecommand{\evsc}[1]{\dimexpr #1*\number\evAvail/\number\evTot\relax}
\ifdefined\evSg\else\newlength{\evSg}\newlength{\evMg}\newlength{\evSb}\newlength{\evLg}\newlength{\evTab}\fi
\ifdefined\senslegbox\else\newsavebox{\senslegbox}\newsavebox{\senstabbox}\fi
\begin{figure}[t]
  \centering
  \captionsetup{skip=2pt}
  \captionsetup[sub]{skip=1pt}
  \settowidth{\evSg}{\includegraphics{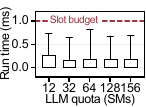}}%
  \settowidth{\evMg}{\includegraphics{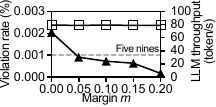}}%
  \settowidth{\evSb}{\includegraphics{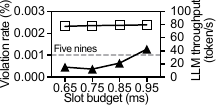}}%
  \settowidth{\evLg}{\includegraphics{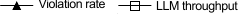}}%
  \def\senstabsetup{\footnotesize\setlength{\tabcolsep}{3pt}\renewcommand{\arraystretch}{0.88}%
    \setlength{\aboverulesep}{1.5pt}\setlength{\belowrulesep}{2pt}}%
  \def\senstabrows{%
      \toprule
      & \textbf{PHY} & \textbf{LLM} & \textbf{Total} \\[-2.5pt]
      & {\scriptsize (GB)} & {\scriptsize (GB)} & {\scriptsize (GB)} \\
      \midrule
      YYR             & 2.58  & 15.24 & 17.82 \\
      CAORA           & 4.95  & 30.02 & 34.97 \\
      Beaver          & 15.03 & 21.20 & 36.23 \\
      \textbf{Glare}  & 20.09 & 23.76 & 43.85 \\
      \bottomrule}%
  \sbox{0}{\senstabsetup\begin{tabular}{lccc}\senstabrows\end{tabular}}%
  \settowidth{\evTab}{\small\sffamily Table~1. \textbf{GPU memory overhead}.}%
  \ifdim\wd0>\evTab\setlength{\evTab}{\wd0}\fi
  \addtolength{\evTab}{0.4em}%
  \sbox{\senstabbox}{\senstabsetup
    \begin{tabular*}{\evTab}[t]{@{\extracolsep{\fill}}lccc}\senstabrows\end{tabular*}}%
  \setlength{\evGap}{0.2em}%
  \setlength{\evTot}{\dimexpr\evSg+\evMg+\evSb\relax}%
  \setlength{\evAvail}{\dimexpr\textwidth-\evTab-3\evGap-1.4em\relax}%
  \sbox{\senslegbox}{\includegraphics[width=\evsc{\evLg}]{figures/margin_slot_legend.pdf}}%
  \begin{minipage}[t]{\dimexpr\evsc{\evSg}+\evGap\relax}
    \vspace{0pt}\centering
    \vspace{\dimexpr\ht\senslegbox+2pt\relax}%
    \includegraphics[width=\evsc{\evSg}]{figures/segment_duration_crop.pdf}
    \par\vspace{4.5pt}%
    \caption{\textbf{Tailored segments}.}
    \label{fig:eval_seg_dist}
  \end{minipage}\hfill
  \begin{minipage}[t]{\dimexpr\evsc{\evMg}+\evsc{\evSb}+2\evGap\relax}\nextfloat
    \vspace{0pt}\centering
    \usebox{\senslegbox}\par\nointerlineskip\vspace{2pt}%
    \begin{subfigure}[b]{\dimexpr\evsc{\evMg}+\evGap\relax}
      \centering
      \includegraphics[width=\evsc{\evMg}]{figures/margin_crop.pdf}
      \caption{Margin $m$}
      \label{fig:eval_sens_m}
    \end{subfigure}\hfill
    \begin{subfigure}[b]{\dimexpr\evsc{\evSb}+\evGap\relax}
      \centering
      \includegraphics[width=\evsc{\evSb}]{figures/slot_budget_sensitivity_crop.pdf}
      \caption{Slot budget}
      \label{fig:eval_sens_budget}
    \end{subfigure}
    \caption{\textbf{Parameter sensitivity}.}
    \label{fig:eval-sens}
  \end{minipage}\hfill
  \begin{minipage}[t]{\evTab}
    \vspace{0pt}\centering
    \captionsetup[table]{position=top, skip=2pt}
    \captionof{table}{\textbf{Overhead}: GPU memory.}
    \label{tab:eval_overhead}
    \usebox{\senstabbox}
  \end{minipage}
\end{figure}

\noindent\textbf{Tailored segments.}
\label{sec:eval:segments}
Fig.~\ref{fig:eval_seg_dist} shows the run-time distribution of tailored segments (\S\ref{sec:LLM segments}) on Llama~2 7B in the busiest period. We show the LLM quotas of five compute lanes for space, as the others show the same tendency. Whereas unsplit kernels can exceed 1~ms (\S\ref{sec:2:drain}), all segments finish within the 0.85~ms slot budget at every quota. So, Glare successfully removes $T_{\mathrm{drain}}$ (\S\ref{sec:eval:switch_overrun}).

\noindent\textbf{Parameter sensitivity.}
\label{sec:eval:sensitivity}
Fig.~\ref{fig:eval-sens} shows the PHY deadline violation rate and the LLM throughput on Llama~2 7B in the busiest period as we vary Glare's two parameters. First, Fig.~\ref{fig:eval_sens_m} varies $m$ (\S\ref{sec:profiler}) from 0 to 0.2. As $m$ grows, the violation rate decreases and falls below the 0.001\% limit from $m = 0.05$, while the LLM throughput barely changes. So, we use $m = 0.15$ that keeps the violation rate safely below the limit at almost no cost of throughput. 
Second, Fig.~\ref{fig:eval_sens_budget} varies the slot budget (\S\ref{sec:LLM segments}) from 65\% to 95\% of the 1~ms slot. As the budget grows, the LLM throughput slightly increases, as more LLM segments are issued in each slot. However, the violation rate exceeds the 0.001\% limit at 95\%, as a segment that runs longer than profiled then overruns the slot. So, we use 85\%, the largest budget that keeps the violation rate below the limit.

\subsection{Overhead}\label{sec:eval:overhead}

\noindent\textbf{GPU memory.}
Table~\ref{tab:eval_overhead} shows the peak GPU memory that each framework occupies while both the PHY and Llama~2 7B run, with the same KV cache pool size for all frameworks. We exclude YYR-99, which gives the LLM no quota (\S\ref{sec:motivation:overview}), and show CAORA-5m and CAORA-1s as one, as they occupy the same memory. YYR occupies the least, as it keeps one context for each workload, and CAORA occupies 2$\times$ as much, as each of its MIG instances holds a workload separately (both incur high $T_{\mathrm{down}}$). In contrast, Beaver and Glare avoid $T_{\mathrm{down}}$ by keeping contexts ready in advance, each with its own state. So, they occupy 2$\times$ and 2.5$\times$ the memory of YYR, respectively. 
Glare occupies 1.2$\times$ the memory of Beaver, as Beaver shares all GPU memory between the PHY and the LLM in one context (\S\ref{sec:gpu-partitioning}), while Glare isolates their spaces with a separate context for each compute lane.%

We believe this cost is acceptable for the gains in \S\ref{sec:eval:main}. The memory is allocated once at startup and takes less than half of the GPU memory, as Glare keeps compute lanes only for the quota levels of its fit chart (\S\ref{sec:skeleton_pairs}), i.e., 11 lanes each for the PHY and the LLM with Llama~2 7B. Also, MIG of CAORA splits the GPU memory into fixed instances, none of which can hold Llama~2 13B (\S\ref{sec:eval:setup}). In contrast, Glare does not split the memory into fixed instances, so it can run Llama~2 13B.

\noindent\textbf{Profiling time.}
The offline profiling takes 5.7~hours for Llama~2 7B and DeepSeek LLM 7B, and 5.8~hours for Llama~2 13B. This profiling includes both 1) measuring the fit quotas of the PHY demands (\S\ref{sec:profiler}) and 2) measuring the run times of the LLM kernels and their splits for LLM kernel tailoring (\S\ref{sec:LLM segments}). The profiling runs once per target LLM before deployment and is repeated only when the operator changes the LLM, so it does not interrupt the RAN.

%% file: 06_relatedworks_conclusion.tex
\section{Related Work}
\label{sec:related_work}
\noindent\textbf{Resource management in RANs.}
Previous studies manage the compute of virtualized RANs on CPUs. vrAIn \cite{vrain}, CloudRIC \cite{cloudric}, and RENC \cite{kalia2025towards} cap grants, modulation orders, or PRBs when compute is short, AIRIC \cite{airic} adjusts the CPU cores of co-located DUs, and Nuberu \cite{garcia2021nuberu} redesigns the DU pipeline to tolerate the shortage. They lower or reshape the RAN traffic itself, whereas AI-and-RAN must not give up RAN traffic for a best-effort AI workload. Concordia \cite{concordia} shares CPU cores between the PHY and best-effort workloads by predicting the worst-case PHY execution time and preempting the best-effort threads. On a GPU, however, launched kernels cannot be preempted (\S\ref{sec:airan}), and partitioning the SMs still leaves the L2 cache and the memory bandwidth shared (\S\ref{sec:gpu-partitioning}). SOTA AI-and-RAN frameworks, CAORA \cite{caora}, YYR \cite{yinyangran}, and Beaver \cite{beaver}, partition a GPU between the PHY and the LLM, but they suffer from quota switcing overrun and protective throttling (\S\ref{sec:motivation}).

\noindent\textbf{GPU sharing for ML serving.}
GPU sharing systems run latency-critical and best-effort ML workloads on one GPU. Orion \cite{strati2024orion}, Tally \cite{zhao2025tally}, and LithOS \cite{skarlatos2025lithos} schedule or slice best-effort kernels so that a high-priority task meets its latency target. However, their target is the latency of an inference request, not a deadline in every 1~ms slot of the PHY. In contrast, Glare sizes the quota so that the two workloads run together, and it finishes every switching before a slot boundary that it knows one slot ahead, while keeping the LLM throughput high.

\section{Discussion}\label{discussion}

\noindent\textbf{Switching of CAORA.}
CAORA-5m switches only once in the busiest period, which follows from two properties of its design. First, CAORA determines the quota every five minutes \cite{caora}, so the 30-minute period has only six quota decisions. Second, CAORA allocates the GPU in MIG instances, each of which is a quarter of the GPU, so a quota can take only a few levels. As a result, only one of the six decisions changes the quota, giving one MIG instance of the LLM to the PHY. On this instance, LLM kernels are still running, so both the PHY and the LLM have $T_{\mathrm{drain}}$ in Fig.~\ref{fig:switch_latency}. However, only the PHY has $T_{\mathrm{down}}$, as the PHY restarts to use the new instance, whereas the LLM just stops using it and runs no inference on it afterwards. In contrast, CAORA-1s switches more frequently, so the PHY and the LLM exhibit both $T_{\mathrm{down}}$ and $T_{\mathrm{drain}}$ values. However, the more frequent switching only makes the results worse (Fig.~\ref{fig:reliability_throughput}), as every switching stalls both workloads for $T_{\mathrm{down}}$.

\noindent\textbf{Different slot durations.}
We evaluate 1~ms uplink slots following prior studies \cite{yinyangran, garcia2021nuberu, concordia, cloudric}. The downlink is lighter than the uplink \cite{concordia, beaver} and is also scheduled by the MAC in advance, so Glare applies as it is and leaves more spare capacity to the LLM. For shorter slots (e.g., 0.5~ms in numerology~1), a lane switch remains far below the slot duration ($\sim$15~$\mu$s, \S\ref{sec:eval:switch_overrun}), and LLM kernel tailoring forms the segments for the smaller slot budget. So, Glare can meet the deadline without any change, at the cost of a lower LLM throughput from more segments.

\noindent\textbf{Different GPUs.}
We use the RTX PRO 6000 because it is the GPU of commercial AI-and-RAN \cite{softbank_aitras_rtxpro}, but Glare is not tied to it. Glare builds its lanes on MPS, which is not limited to specific GPUs, unlike MIG \cite{nvidia_mig}. So, Glare can be implemented on other GPUs such as the A100 and the H100.

\section{Conclusion}
\label{sec:conclusion}
This paper presents Glare that achieves both carrier-grade PHY reliability and high LLM throughput for AI-and-RAN.
To solve quota switching overrun, Glare decouples persistent memory bases from pre-created compute lanes, tailors LLM kernels into sub-slot segments, and orchestrates switches one slot ahead. To eliminate protective throttling, Glare sizes per-slot SM quotas alongside the LLM to absorb co-run slowdown without pausing the LLM. Evaluated on NVIDIA AI Aerial with real-world RAN workloads and three LLMs, Glare achieves 99.999\% PHY reliability---reducing deadline violations more than three orders of magnitude---and improves LLM throughput by up to 3.85$\times$ over SOTA frameworks. We believe Glare provides a practical foundation for reliable and unthrottled GPU-accelerated RAN infrastructure. 

Ethics: This work does not raise any ethical issues.%

%% file: Appendix.tex
\section{Workload Details}
\label{app:workload}
\label{xx}

\subsection{PHY Workload}
\label{app:trace}
The PHY workload is based on a public trace that includes the uplink transmissions of real-world LTE cells at millisecond resolution \cite{traffictrace}. 
No public 5G trace has this resolution, so we follow prior work \cite{concordia} and synthesize a 5G NR uplink workload from the LTE trace. Each 1~ms TTI of the trace maps to one slot (\S\ref{sec:airan}). 
We scale the per-TTI data volume to 5G NR levels while preserving its variation over time.
We aggregate traffic from multiple cells to form the workload of one DU.

We use different days of the trace for profiling and evaluation.
We build the fit chart from one day of the trace (\S\ref{sec:profiler}) and use only slots from later days for all experiments in \S\ref{sec:motivation} and \S\ref{implementation_and_evaluation}.
We select two 30-minute periods from the evaluation days (\S\ref{sec:eval:setup}).
The busiest period has the highest mean PHY demand, and the typical period has the mean PHY demand closest to the daily mean.

\subsection{Slot-to-Slot Variation of PHY Demand}
\label{app:variation}
The PHY demand varies widely from slot to slot (\S\ref{sec:gpu-partitioning}).
We compare the uplink data volume across non-empty slots in the trace.
Each non-empty slot carries at least one TB.
Within a single second, the heaviest slot carries 80$\times$ as much data as the lightest non-empty slot.
Over a day, the heaviest 1\% of non-empty slots carry at least 18$\times$ as much data as the median non-empty slot.
In CAORA and YYR, heavy and light slots within the same window receive the same PHY quota because the quota is fixed for 1~s or longer.
A quota large enough for a heavy slot therefore gives the PHY more SMs than it needs in most slots of the window (\S\ref{sec:motivation:c2}).

\subsection{LLM Workload}
\label{app:llm}
The LLM serves prompts from TeleQnA \cite{maatouk2025teleqna}, a benchmark of telecommunications questions. We use the base versions of three models: Llama~2 7B, Llama~2 13B \cite{llama2}, and DeepSeek LLM 7B \cite{deepseekllm}. Every framework runs the same model, prompts, and serving configuration, so the frameworks differ only in how they partition the GPU.

\section{Implementation Details}
\label{sec:eval:implementation}
\label{sec:eval:impl}
We implement Glare in C++/CUDA and Python. The PHY is built on the PUSCH receiver pipeline of cuPHY in NVIDIA AI Aerial \cite{nvidia:aerial_ngc}, which runs the whole uplink PHY from channel estimation to LDPC decoding. The LLM engine is built on PyTorch, and its kernels and CUDA graphs follow vLLM \cite{vllm_cuda_graphs}. The PHY and the LLM run as separate processes, and the slot orchestrator runs on the CPU.

\noindent\textbf{Building lanes on MPS.}
Among the partitioning mechanisms (\S\ref{sec:gpu-partitioning}), we build lane switching on MPS \cite{nvidia_mps}. GC keeps the contexts of every quota ready, but it places the PHY and the LLM in one CUDA context, so the two cannot be implemented independently. With MPS, the PHY and the LLM stay in separate processes with their own address spaces. As a side benefit, MPS also bounds the GPU memory of each process, and we set this bound for the LLM so that its KV cache pool stays within the memory left to it (\S\ref{sec:skeleton_pairs}). However, MPS as it is cannot switch a quota without a restart (\S\ref{sec:motivation:c1}). We explain the three limitations of MPS behind this and how Glare overcomes each.

First, MPS fixes the SM quota of a context when the context is created. So, at startup, Glare creates one MPS client context for each workload at every quota level that the fit chart returns, which is a compute lane (\S\ref{sec:skeleton_pairs}), and it creates or destroys no context at run time. For Llama~2 7B, the fit chart returns 11 of the 23 quota levels of our GPU, so Glare keeps 11 PHY compute lanes and 11 LLM compute lanes in GPU memory.

Second, every MPS context has its own address space. If each compute lane kept its own data, the GPU memory would grow with the number of lanes, e.g., one copy of the LLM weights and the KV cache per lane. Instead, the memory base of a workload allocates its data once, and every compute lane of the workload maps this memory through CUDA IPC \cite{nvidia_cuda_ipc_2026_misc}, which lets a context map the GPU memory that another context allocated. The mapping is done once, when a lane is created. So, all lanes stay ready on the GPU at the same time with one copy of the data, and a lane switch maps and copies nothing.

Third, an MPS context does not carry the execution progress of a workload over to another context. As the intermediate results of the LLM stay in the memory base (\S\ref{sec:skeleton_pairs}), the lane that receives the next segment continues the inference without repeating any work. The cost of dispatching a segment to another lane is included in our measured $T_{\mathrm{down}}$ (\S\ref{sec:eval:switch_overrun}).

\noindent\textbf{Fit chart.}
The quota profiler builds the fit chart from one day of the trace (Appendix \ref{app:trace}). It replays every distinct PHY demand of the day at each quota level, alongside prefill and alongside a decode step of the target LLM (\S\ref{sec:profiler}). For $\lambda$ in Eq. \eqref{eq:demand_index}, the profiler searches a logarithmic grid and takes the value with the least over-allocation on the profiled demands. For the margin $m$ in Eq. \eqref{eq:quota_map}, the profiler tests the fit chart on demands that it has not seen. It leaves out a part of the profiled demands, builds the fit chart from the rest, and looks up the left-out demands, whose fit quotas are already measured, as if they were unseen demands at run time. It takes the smallest $m$ with which every left-out demand gets at least its measured fit quota, which gives $m = 0.15$ (\S\ref{sec:eval:ablation}).

\noindent\textbf{Segments.}
The slot budget (\S\ref{sec:LLM segments}) is 0.85~ms, which leaves 0.15~ms of a slot for the delay of issuing a segment and for the run-time variance. Glare does not compute the size of a segment from the run time of the whole kernel but measures it. During the profiling above, it measures every kernel at every quota level, and only for the kernels that exceed the slot budget, it measures the candidate chunk sizes. Among them, it keeps the largest chunks with which every segment finishes within the slot budget (\S\ref{sec:LLM segments}). For an attention kernel that is split by preceding tokens, the partial result that a segment passes to the next one is the state of the online softmax \cite{milakov2018online}, i.e., the running weighted sum and the running total of the weights, and the last segment divides the sum by the total once. A group of short kernels is recorded as a CUDA graph for each LLM compute lane before the LLM starts serving, so issuing such a segment at run time is a single graph launch.

\section{Baselines and Ideal Throughput}
\label{app:baselines}
All frameworks run the same PHY and LLM engine as Glare (Appendix \ref{sec:eval:implementation}). The SOTA frameworks launch each decode step of the LLM as one CUDA graph, as existing serving engines do (\S\ref{sec:airan}). As none of them has released its code yet, we faithfully implement each of them as its paper describes, with the configurations that the paper reports to perform best.

\noindent\textbf{CAORA.}
CAORA partitions the GPU with MIG and keeps the layout of the instances fixed \cite{caora}. It creates the instances of the smallest profile in advance, which are four 1g.24gb instances on our GPU, and a switching only reassigns the instances between the workloads. We use a quota determination interval of five minutes, the interval in the evaluation of CAORA, and also 1~s to examine more frequent switching (\S\ref{discussion}). One instance has 24~GB of memory and cannot hold the weights of Llama~2 13B, so we evaluate CAORA only with the 7B models (\S\ref{sec:eval:setup}).

\noindent\textbf{YYR.}
YYR shares the GPU through MPS and determines the PHY quota every second, so that at least a target fraction of the TBs in the next second is predicted to meet the deadline \cite{yinyangran}. We use targets of 90\%, its default, and 99\%, the most stringent one that it evaluates. While a switching keeps the PHY off the GPU, YYR runs the L1 pipeline on the CPU, for which we use the implementation of OpenAirInterface \cite{openairinterface5g}.

\noindent\textbf{Beaver.}
Beaver partitions the SMs with GC and determines the quota for every slot \cite{beaver}. It creates in advance one green context for the PHY and one for the LLM at every quota level. Before each slot, it takes the smallest PHY quota whose predicted latency meets the deadline for the TBs of the slot, using a latency model fitted offline to the PHY. The two workloads then launch their new kernels in the green contexts of this quota, while the kernels that are already running finish in their previous contexts. To protect the PHY from the contention on memory, the PHY kernels set a shared flag during each memory-critical phase, and the LLM kernels check it before a memory-intensive operation and wait while it is set (\S\ref{sec:gpu-partitioning}).

\noindent\textbf{Ideal throughput.}
The ideal throughput (\S\ref{sec:motivation:overview}) is the throughput of an LLM that runs alone on the spare capacity of every slot with zero switching overhead. To obtain it, we first measure the PHY floor of each slot (\S\ref{sec:gpu-partitioning}) by running the PHY alone at each quota level over repeated runs and taking the smallest level that meets the deadline in every run. We also measure the throughput of the LLM running alone at each number of SMs, with the same model, prompts, and serving configuration as in the experiments. The ideal throughput is then the measured throughput at the SMs left after the PHY floor, averaged over all slots.

\section{Artifacts}
\label{app:artifacts}
We intend to open-source Glare together with our implementations of CAORA, YYR, and Beaver. The release will include the source code, the experiment configurations, and the scripts for building the workload and regenerating the results reported in this paper, as well as a guide for preparing the testbed. Third-party components, i.e., NVIDIA AI Aerial, the LLM weights, and the trace, will not be redistributed, and the guide explains how to obtain them from their owners.